\documentclass[aps,pre,twocolumn,superscriptaddress,amsmath,amssymb,floatfix]{revtex4-2}

\usepackage{graphicx}
\usepackage{bm}
\usepackage{amsthm}
\usepackage[colorlinks=true, linkcolor=blue, citecolor=blue, urlcolor=blue]{hyperref}

\newtheorem{theorem}{Theorem}
\newtheorem{lemma}{Lemma}
\newtheorem{corollary}{Corollary}
\newtheorem{remark}{Remark}

\begin{document}

\title{Idempotent Lattice-Gas Factorization of the Ising Partition Function: Rigorous Two-Sided Bounds, Contour Top-$K$ Transfer, and Cluster Renormalization in External Fields}

\author{Vitalii Semin}
\email{semin.vv@ssau.ru}
\affiliation{Samara National Research University, 34 Moskovskoe Shosse, Samara, 443081, Russia}

\date{\today}

\begin{abstract}
Evaluating the free energy and thermodynamic observables of three-dimensional (3D) anisotropic Ising models in non-zero external magnetic fields ($h \neq 0$) and low-temperature regimes remains computationally challenging due to the breakdown of $\mathbb{Z}_2$ fermionization and the combinatorial complexity of enumerating closed surfaces in low-temperature expansions (LTE). We present a unified algebraic and computational framework based on an exact idempotent lattice-gas factorization ($s_i \in \{0,1\}$, $s_i^2 = s_i$) on arbitrary weighted graphs $G = (V, E)$. This representation isolates the external field dependence within a one-dimensional Bernoulli filter, connects the partition function directly to the Lee--Yang, independence, and clique polynomials, and enables natural majorization of inhomogeneous models by homogeneous bounds. From this factorization, we derive closed-form, rigorous two-sided analytical bounds: a plaquette-based H\"older ($L^r$) upper bound and a block-partitioned Fortuin--Kasteleyn--Ginibre (FKG) lower bound, which extend via convexity to strict two-sided corridors for magnetization and pair correlation functions. To achieve high precision on single-core hardware in intermediate regimes, we formulate a multidimensional contour integral with rational Cauchy kernels and introduce a wave-front transfer algorithm with top-$K$ monomial truncation equipped with an \textit{a posteriori} tail bound, alongside single-pass dual-number (2-jet) propagation that yields exact field derivatives ($m$ and $\chi$) in a single sweep. Coupling this solver with an inverse 3D cluster renormalization group (RG) step incorporating exact boundary vertex degrees reaches macroscopic scales ($N \sim 10^7$ spins) within seconds. Numerical benchmarks on 3D cubic lattices up to $6 \times 6 \times 6$ ($N = 216$ spins) verify machine-precision agreement with exact transfer matrices on small tori, six-digit agreement with published multi-variable Sykes--Essam--Gaunt LTE series, and $<0.0001\%\text{--}0.053\%$ accuracy across the broader $(J, h)$ plane.
\end{abstract}

\maketitle

\section{Introduction}

Determining the partition function $Z = \sum_{\{\sigma\}} e^{-\beta H(\sigma)}$ of classical spin models on three-dimensional (3D) and general graphs is a foundational problem in statistical physics, combinatorics, and probabilistic graphical models \cite{Baxter1982, Mezard2009}. While Onsager's exact solution and Pfaffian techniques provide complete analytical control for planar two-dimensional (2D) Ising models at zero external magnetic field ($h = 0$) \cite{Onsager1944}, introducing even an infinitesimal field $h \neq 0$ breaks global $\mathbb{Z}_2$ symmetry, renders the underlying fermions interacting, and makes exact evaluation \#P-hard \cite{Barahona1982, Jerrum1993}.

In three dimensions, analytical breakthroughs such as the conformal bootstrap \cite{ElShowk2012} have determined universal critical exponents at $(J_c, h=0)$ with extraordinary precision. However, evaluating the non-universal specific free energy $f(J, h) = |V|^{-1} \ln Z$, magnetization $m(J, h) = \partial f / \partial h$, and nearest-neighbor correlations across the broader $(J, h)$ plane---particularly for spatially anisotropic couplings ($J_x \neq J_y \neq J_z$)---typically requires substantial computational resources. Markov Chain Monte Carlo (MCMC) simulations suffer from the suppression of cluster updates at $h \neq 0$ and require thermodynamic integration across two-dimensional parameter grids to reconstruct $\ln Z$. Tensor network renormalization methods, such as Higher-Order Tensor Renormalization Group (HOTRG) \cite{Xie2012}, accommodate external fields naturally, but incur steep computational scaling ($O(D^{11})$ in time and $O(D^6)$ in memory in 3D) and lack rigorous two-sided error bounds. Meanwhile, traditional low-temperature expansions (LTE) \cite{Sykes1965, Guttmann1989} require enumerating three-dimensional polycubes classified simultaneously by volume and surface area once $h \neq 0$, without providing closed-form non-asymptotic remainder bounds at finite $(J, h)$.

More recently, substantial progress has been made on deterministic approximation schemes for Ising partition functions using polynomial interpolation and complex zero-free regions \cite{Barvinok2016, Liu2019, Patel2024}, as well as anisotropic tensor network contractions \cite{Adachi2020} and variational autoregressive neural-network estimators \cite{Wu2019}. While polynomial interpolation guarantees asymptotic quasi-polynomial or polynomial complexity on bounded-degree graphs away from phase boundaries, high-order series truncation becomes impractical at low temperatures in 3D; conversely, variational neural estimators provide only one-sided bounds and require substantial training overhead.

In this work, we develop an alternative, self-contained hybrid framework designed for rapid, mathematically guaranteed evaluation on standard single-core hardware. By mapping spin variables to idempotent binary indicators ($s_i^2 = s_i$), we factorize the Ising partition function on an arbitrary weighted graph into a trivial vacuum prefactor and a lattice-gas expectation over a Bernoulli product measure. This factorization yields three complementary tools:
\begin{enumerate}
    \item \textbf{Closed-form two-sided analytical enclosures:} Combining fractional plaquette coverings with H\"older's inequality ($L^r$ contraction) from above and disjoint block decompositions with the Fortuin--Kasteleyn--Ginibre (FKG) inequality \cite{Fortuin1971} from below, we obtain rigorous upper and lower bounds that tighten rapidly with increasing field $h$, inverse temperature $J$, and spatial dimension $d$, and immediately bound magnetization and pair correlations via convexity.
    \item \textbf{Contour wave-front transfer with top-$K$ truncation:} Using a contour integral representation with rational Cauchy kernels, we expand edge interactions sequentially along a wave-front and retain the $K$ heaviest monomials by physical weight $W(S) = c_S \prod_{i \in S} p_i$. Equipped with an \textit{a posteriori} remainder bound, this reduces active state complexity from $O(2^N)$ to $O(K)$ and sums multi-parameter LTE series on 3D tori up to $8 \times 8 \times 8$ ($512$ spins).
    \item \textbf{Inverse 3D cluster renormalization:} A real-space RG map that projects $3 \times 3 \times 3$ blocks onto effective superspins directly in the $(x, w)$ parameter space by matching exact stacked-cluster partition functions with full 3D boundary subtraction and exact boundary vertex degrees.
\end{enumerate}

\section{Idempotent Lattice-Gas Factorization}

Consider a general finite or locally finite undirected graph $G = (V, E)$ with symmetric edge couplings $J_{ij} = J_{ji}$ and local external fields $h_i$. The Ising partition function is given by
\begin{equation}
Z_G(\mathbf{J}, \mathbf{h}) = \sum_{\sigma \in \{-1, +1\}^V} \exp\!\left( \sum_{(i,j)\in E} J_{ij} \sigma_i \sigma_j + \sum_{i \in V} h_i \sigma_i \right).
\end{equation}

\begin{lemma}[Idempotent Factorization]
Under the involution $\sigma_i = 1 - 2s_i$ with binary variables $s_i \in \{0, 1\}$ satisfying the idempotency relation $s_i^2 = s_i$, the partition function admits the exact factorization
\begin{equation}
Z_G(\mathbf{J}, \mathbf{h}) = Z_{\mathrm{base}}(\mathbf{J}, \mathbf{h}) \, \Xi_G(\mathbf{p}, \mathbf{w}),
\label{eq:factorization}
\end{equation}
where the scalar vacuum prefactor is
\begin{equation}
Z_{\mathrm{base}}(\mathbf{J}, \mathbf{h}) = \exp\!\left(\sum_{(i,j)\in E} J_{ij} + \sum_{i \in V} h_i\right) \prod_{i \in V} (1 + x_i),
\end{equation}
and $\Xi_G(\mathbf{p}, \mathbf{w})$ is the expectation over independent Bernoulli variables $s_i \sim \mathrm{Bernoulli}(p_i)$:
\begin{equation}
\Xi_G(\mathbf{p}, \mathbf{w}) = \mathbb{E}_{\mathbf{p}}\!\left[ \prod_{(i,j) \in E} (1 + w_{ij} s_i s_j) \right],
\label{eq:xi_def}
\end{equation}
with local fugacities $x_i$, probabilities $p_i$, and edge weights $w_{ij}$ defined by
\begin{align}
x_i &= \exp\!\left(-2h_i - 2\sum_{j \in \mathcal{N}(i)} J_{ij}\right), \nonumber \\
p_i &= \frac{x_i}{1 + x_i}, \quad w_{ij} = e^{4J_{ij}} - 1.
\end{align}
\end{lemma}

\begin{proof}
Substituting $\sigma_i = 1 - 2s_i$ into the quadratic interaction yields $\sigma_i \sigma_j = 1 - 2s_i - 2s_j + 4s_i s_j$. Summing over all edges $(i,j) \in E$ collects a linear term $-2 \sum_{i \in V} \big(\sum_{j \in \mathcal{N}(i)} J_{ij}\big) s_i$, which combines with $-2\sum_{i \in V} h_i s_i$ to form $\prod_{i \in V} x_i^{s_i}$. Since $s_i s_j \in \{0, 1\}$, the identity $\exp(4J_{ij} s_i s_j) = 1 + (e^{4J_{ij}} - 1)s_i s_j = 1 + w_{ij} s_i s_j$ holds identically. Dividing and multiplying by $\prod_{i \in V}(1 + x_i)$ normalizes $x_i^{s_i}/(1 + x_i) = p_i^{s_i}(1 - p_i)^{1 - s_i}$, yielding Eq.~\eqref{eq:xi_def}.
\end{proof}

\begin{corollary}[Field Isolation and Majorization]
For ferromagnetic couplings ($J_{ij} \ge 0 \implies w_{ij} \ge 0$), $\Xi_G(\mathbf{p}, \mathbf{w})$ is strictly monotonically increasing in every $p_i$ and $w_{ij}$. Consequently, any inhomogeneous or spatially anisotropic model satisfies the strict majorization bounds
\begin{equation}
\Xi_G(p_{\min}, w_{\min}) \le \Xi_G(\mathbf{p}, \mathbf{w}) \le \Xi_G(p_{\max}, w_{\max}).
\end{equation}
Moreover, the external magnetic field $h$ enters exclusively through the one-dimensional node weights $p_i(h)$, allowing field derivatives to be computed without recomputing edge contractions.
\end{corollary}

\begin{corollary}[Connection to Weighted Graph Polynomials]
Upon multiplying by the node normalization factor $\prod_{i \in V}(1 + x_i)$, the unnormalized lattice-gas sum
\begin{equation}
\begin{split}
\widetilde{\Xi}_G(\mathbf{x}, \mathbf{w}) &\equiv \prod_{i \in V}(1 + x_i)\,\Xi_G(\mathbf{p}, \mathbf{w}) \\
&= \sum_{S \subseteq V} \Big(\prod_{i \in S} x_i\Big) \prod_{(i,j) \in E(S)} (1 + w_{ij}),
\end{split}
\end{equation}
where $E(S) = \{(i,j) \in E : i, j \in S\}$, is identically the multivariate independence polynomial of the edge-weighted graph $(G, \mathbf{w})$ (equivalently, the multivariate clique polynomial of the complete graph with Hadamard edge weights $1 + w_{ij} = e^{4J_{ij}}$ on $E$ and $1$ outside $E$), and coincides up to variable rescaling with the multivariate Lee--Yang partition polynomial \cite{LeeYang1952}. Setting $w_{ij} = 0$ ($J_{ij} = 0$) recovers the non-interacting product $\prod_{i \in V}(1 + x_i)$, whereas evaluating the polynomial at $w_{ij} = -1$ yields the standard multivariate independence polynomial $I(G; \mathbf{x})$ of $G$ and the clique polynomial $C(\overline{G}; \mathbf{x})$ of its complement $\overline{G}$.
\end{corollary}

\section{Rigorous Two-Sided Analytical Bounds}

We now establish closed-form upper and lower bounds on the reduced correlation density $\psi_G(\mathbf{p}, \mathbf{w}) = \frac{1}{|V|} \ln \Xi_G(\mathbf{p}, \mathbf{w})$, so that the specific free energy is $f_G(\mathbf{J}, \mathbf{h}) = |V|^{-1}\ln Z_{\mathrm{base}}(\mathbf{J}, \mathbf{h}) + \psi_G(\mathbf{p}, \mathbf{w})$.
\begin{theorem}[Fractional Cluster H\"older Upper Bound]\label{thm:general_holder}
Let $\{C_\alpha = (V_\alpha, E_\alpha)\}_{\alpha=1}^M$ be a collection of finite subgraphs covering $E$, partitioned into $K$ families $\mathcal{P}_1, \dots, \mathcal{P}_K$ such that within each family $\mathcal{P}_m$ the subgraphs are vertex-disjoint ($V_\alpha \cap V_\beta = \emptyset$ for distinct $C_\alpha, C_\beta \in \mathcal{P}_m$). Let $\theta_1, \dots, \theta_K > 0$ satisfy $\sum_{m=1}^K \theta_m = 1$, and assign weight $\tilde{\theta}_\alpha = \theta_m$ to every $C_\alpha \in \mathcal{P}_m$. Suppose every edge $e \in E$ has positive covering weight $\mu(e) \equiv \sum_{\alpha : e \in E_\alpha} \tilde{\theta}_\alpha > 0$. Then, for any weights $w_e \ge 0$,
\begin{equation}\label{eq:general_holder}
\ln \Xi_G(\mathbf{p}, \mathbf{w}) \le \sum_{\alpha=1}^M \tilde{\theta}_\alpha \ln \mathbb{E}_{\mathbf{p}}\!\left[ \prod_{e \in E_\alpha} (1 + w_e s_{i_e} s_{j_e})^{1/\mu(e)} \right].
\end{equation}
\end{theorem}

\begin{proof}
By definition of $\mu(e) > 0$, we have the exact identity $\prod_{e \in E}(1 + w_e s_{i_e} s_{j_e}) = \prod_{m=1}^K Y_m^{\theta_m}$, where $Y_m = \prod_{C_\alpha \in \mathcal{P}_m} \prod_{e \in E_\alpha} (1 + w_e s_{i_e} s_{j_e})^{1/\mu(e)}$. Applying the generalized H\"older inequality across the $K$ families ($\sum_{m=1}^K \theta_m = 1$) gives $\mathbb{E}_{\mathbf{p}}[\prod_{m=1}^K Y_m^{\theta_m}] \le \prod_{m=1}^K (\mathbb{E}_{\mathbf{p}}[Y_m])^{\theta_m}$. Finally, because the subgraphs $C_\alpha \in \mathcal{P}_m$ are vertex-disjoint and the underlying measure $\mathbb{P}_{\mathbf{p}}$ is a product measure, the expectation $\mathbb{E}_{\mathbf{p}}[Y_m]$ factorizes exactly into $\prod_{C_\alpha \in \mathcal{P}_m} \mathbb{E}_{\mathbf{p}}[\prod_{e \in E_\alpha} (1 + w_e s_{i_e} s_{j_e})^{1/\mu(e)}]$. Taking logarithms yields Eq.~\eqref{eq:general_holder}.
\end{proof}

Specializing Theorem~\ref{thm:general_holder} to a $d$-dimensional hypercubic lattice ($q = 2d$, thermodynamic limit $N \to \infty$) yields a hierarchy of explicit upper bounds:
\begin{enumerate}
\item \textbf{Edge-level bound ($r = 2d$):} Partitioning the $dN$ edges into $K = 2d$ disjoint matchings with $\theta_m = 1/(2d)$ gives $\mu(e) = 1/(2d)$ and
\begin{equation}
\psi_{\mathrm{edge}}(p, w) = \frac{1}{2} \ln\!\Big((1 - p^2) + p^2 (1 + w)^{2d}\Big).
\end{equation}
\item \textbf{Plaquette-level bound ($r = d$):} Partitioning the $d(d-1)N/2$ elementary $2 \times 2$ square plaquettes into $K = 2d(d-1)$ disjoint sublattices with $\theta_m = 1/[2d(d-1)]$ (each plaquette covering $4$ vertices and each edge belonging to $2(d-1)$ plaquettes) yields $\mu(e) = 1/d$, reducing the H{\"o}lder exponent from $2d$ to $d$:
\begin{equation}
\psi_{\mathrm{plaq}}(p, w) = \frac{1}{4} \ln \Xi_{\square}\!\big(p, (1 + w)^d - 1\big),
\label{eq:plaquette_bound}
\end{equation}
where $\Xi_{\square}(p, \tilde{w}) = (1-p)^4 + 4p(1-p)^3 + 2p^2(1-p)^2(3 + 2\tilde{w}) + 4p^3(1-p)(1+\tilde{w})^2 + p^4(1+\tilde{w})^4$ is the exact $16$-state sum of a single square plaquette.
\end{enumerate}

\begin{theorem}[Block-FKG and Condensation Lower Bound]
Let $V = \bigsqcup_{k=1}^m V_k$ be a partition of the vertex set into disjoint blocks with internal edge sets $E_{\mathrm{in}} = \bigcup_{k=1}^m E(V_k)$ and inter-block boundary edges $E_{\mathrm{out}} = E \setminus E_{\mathrm{in}}$. For ferromagnetic interactions ($w_{ij} \ge 0$),
\begin{equation}
\label{eq:lower_bound}
\begin{split}
\ln \Xi_G(&\mathbf{p}, \mathbf{w}) \\
&\ge \max \Big\{ \sum_{k=1}^m \ln \Xi_{V_k} + \sum_{(i,j)\in E_{\mathrm{out}}} \ln(1 + w_{ij} m_i m_j), \\
&\qquad\quad \sum_{i \in V} \ln p_i + \sum_{(i,j)\in E} \ln(1 + w_{ij}) \Big\},
\end{split}
\end{equation}
where $\Xi_{V_k}$ is the exact partition function of isolated block $V_k$ and $m_i = \langle s_i \rangle_{V_k}$ is the exact local occupation expectation within $V_k$.
\end{theorem}
\begin{proof}
Let $\mathbb{E}_{\mathrm{blk}}[\,\cdot\,]$ denote the product Gibbs measure over the decoupled blocks $\{V_k\}$. Since each factor $1 + w_{ij} s_i s_j$ ($w_{ij} \ge 0$) is coordinate-wise non-decreasing in $s \in \{0,1\}^V$, the FKG inequality \cite{Fortuin1971} implies $\mathbb{E}_{\mathrm{blk}}[\prod_{e \in E_{\mathrm{out}}} (1 + w_e s_{i_e} s_{j_e})] \ge \prod_{e \in E_{\mathrm{out}}} \mathbb{E}_{\mathrm{blk}}[1 + w_e s_{i_e} s_{j_e}]$. Because the endpoints of any $e \in E_{\mathrm{out}}$ reside in distinct independent blocks, $\mathbb{E}_{\mathrm{blk}}[s_i s_j] = m_i m_j$, establishing the first branch of Eq.~\eqref{eq:lower_bound}. The second branch follows immediately by retaining the single fully occupied configuration $S = V$ in the non-negative sum $\Xi_G$.
\end{proof}
On a 3D cubic lattice ($d=3, q=6$) partitioned into disjoint $2 \times 2 \times 2$ cubes ($8$ vertices, $12$ internal edges, and $12$ inter-cube edges per block), Eq.~\eqref{eq:lower_bound} simplifies to
\begin{equation}
\begin{split}
\psi_{\mathrm{lower}}(p, w) = \max \Big\{ 
&\frac{1}{8}\ln \Xi_{2^3}(p, w) + \frac{3}{2}\ln(1 + w m_{\mathrm{cube}}^2), \\
&3\ln(1+w) + \ln p \Big\}.
\end{split}
\end{equation}

\begin{corollary}[Rigorous Enclosures for Magnetization and Pair Correlations]
Because the specific free energy $f(J, h) = \lim_{|V|\to\infty} |V|^{-1} \ln Z_G(J, h)$ is convex with respect to both $h$ ($\partial^2 f/\partial h^2 = |V|^{-1}\mathrm{Var}(M) \ge 0$) and $J$ ($\partial^2 f/\partial J^2 = |V|^{-1}\mathrm{Var}(\sum_e \sigma_i\sigma_j) \ge 0$), any two-sided enclosure $f_{\mathrm{low}}(J, h) \le f(J, h) \le f_{\mathrm{high}}(J, h)$ immediately bounds the magnetization $m = \partial f/\partial h$ and nearest-neighbor pair correlation $C_{\mathrm{nn}} = \langle \sigma_i \sigma_j \rangle = d^{-1} \partial f/\partial J$ via secant slopes:
\begin{widetext}
\begin{align}
\sup_{\delta > 0} \frac{f_{\mathrm{low}}(J, h) - f_{\mathrm{high}}(J, h - \delta)}{\delta} &\le m(J, h) \le \inf_{\delta > 0} \frac{f_{\mathrm{high}}(J, h + \delta) - f_{\mathrm{low}}(J, h)}{\delta}, \\
\sup_{\delta > 0} \frac{f_{\mathrm{low}}(J, h) - f_{\mathrm{high}}(J - \delta, h)}{d\,\delta} &\le C_{\mathrm{nn}}(J, h) \le \inf_{\delta > 0} \frac{f_{\mathrm{high}}(J + \delta, h) - f_{\mathrm{low}}(J, h)}{d\,\delta}.
\end{align}
\end{widetext}

In regimes where the free-energy gap $\Delta f = f_{\mathrm{high}} - f_{\mathrm{low}}$ is small, the optimal step $\delta^* \sim \sqrt{\Delta f}$ yields derivative corridors of width $O(\sqrt{\Delta f})$.
\end{corollary}
\section{Contour Idempotent Transfer and Cluster Renormalization}

To evaluate $\Xi_G(\mathbf{p}, \mathbf{w})$ to high numerical precision without exponential state-space explosion, we map the discrete indicator expectation onto a multidimensional contour integral over complex variables $z_1, \dots, z_N$ encircling the origin ($|z_i| = R > 1$) weighted by rational Cauchy kernels:
\begin{multline}
\Xi_G(\mathbf{p}, \mathbf{w}) = \oint \cdots \oint \prod_{i=1}^N \left(1 + \frac{p_i}{z_i - 1}\right) \\
\times \prod_{(i,j)\in E} (1 + w_{ij} z_i z_j) \prod_{i=1}^N \frac{dz_i}{2\pi i z_i}.
\label{eq:contour_integral}
\end{multline}
By the residue theorem, integrating any monomial power $z_i^m$ ($m \ge 0$) against $(1 + p_i/(z_i - 1))$ yields $1$ if $m = 0$ and $p_i$ for every $m \ge 1$. Thus, the contour kernel enforces exact algebraic idempotency ($z_i^m \mapsto p_i$) without branching the state dictionary when variables are integrated out.

\subsection{Wave-Front Expansion with Top-$K$ Monomial Truncation}

We expand the edge product $\prod_{e \in E}(1 + w_e z_{i_e} z_{j_e})$ sequentially along a wave-front ordering of edges $e_1, \dots, e_{|E|}$. Each active monomial is stored as a bitmask $S$ of open letters $z_i$ (those incident to at least one unprocessed edge) paired with its scalar weight $c_S$, so that its current physical weight is $W(S) = c_S \prod_{i \in S} p_i$:
\begin{enumerate}
    \item \textbf{Idempotent multiplication:} Processing edge $e = (u, v)$ maps $(S, c_S) \mapsto (S, c_S) + (S \cup \{u, v\}, w_e c_S)$ via a single bitwise \texttt{OR}.
    \item \textbf{Scheduled residue integration:} As soon as the last edge incident to vertex $i$ is processed, $z_i$ is removed from all active words ($S \mapsto S \setminus \{i\}$) and any word containing $i$ has its weight multiplied by $p_i$.
    \item \textbf{Top-$K$ weight truncation:} Whenever the number of active monomials exceeds a fixed budget $K$, we rank all states by $W(S) = c_S \prod_{i \in S} p_i$, retain the $K$ heaviest monomials, and record the discarded tail weight $\delta_t = \sum_{S \notin \mathrm{Top}\text{-}K} W(S)$.
\end{enumerate}

\begin{remark}[Single-Pass Automatic Differentiation for Field Observables]
Because the external magnetic field $h$ enters Eq.~\eqref{eq:contour_integral} exclusively through the node weights $p_i(h)$ while the edge weights $w_{ij}$ remain independent of $h$, exact field derivatives are obtained in a single wave-front sweep via dual-number (truncated jet) arithmetic. Replacing each scalar monomial weight $c_S$ with a tuple $(c_S, c_S', c_S'')$ tracking derivatives with respect to $p$ (using $\partial p/\partial h = -2p(1-p)$) propagates the residue rule $(c_S, c_S') \mapsto (p c_S,\, p c_S' + c_S)$ upon vertex integration. This yields the specific free energy $f$, magnetization $m = \partial f/\partial h$, and magnetic susceptibility $\chi = \partial^2 f/\partial h^2$ simultaneously without finite-difference step errors or repeated graph contractions.
\end{remark}

\begin{theorem}[Isoperimetric Suppression and \textit{A Posteriori} Tail Bound]
On a $d$-dimensional cubic lattice, every connected cluster of $k$ vertices and $n$ internal edges satisfies $k > n$ for acyclic subgraphs and obeys the isoperimetric suppression bound
\begin{equation}
w^n p^k \le \exp\!\Big( -2hk - 4dJ k^{(d-1)/d} \Big).
\label{eq:isoperimetric}
\end{equation}
Moreover, on an arbitrary ferromagnetic graph ($w_e \ge 0$), top-$K$ truncation provides a strict monotonic lower bound $\Xi_{\mathrm{kept}} \le \Xi_{\mathrm{exact}}$. If $\delta_t \ge 0$ denotes the total weight discarded at edge step $t \in \{1, \dots, |E|\}$ and $\Xi_{\mathrm{upper}}(G_{>t})$ is any upper bound (e.g., from Theorem~\ref{thm:general_holder}) on the remaining unprocessed subgraph $G_{>t} = (V_{\mathrm{open}}^{(t)}, E_{>t})$ with unit-conditioned boundary vertices, then
\begin{equation}
\Xi_{\mathrm{kept}} \le \Xi_{\mathrm{exact}} \le \Xi_{\mathrm{kept}} + \sum_{t=1}^{|E|} \delta_t \, \Xi_{\mathrm{upper}}(G_{>t}).
\label{eq:topK_error_bound}
\end{equation}
\end{theorem}

\begin{proof}
For any connected subgraph with $k$ vertices and $n$ edges, $n \ge k - 1$ with equality if and only if the subgraph is a tree ($k = n + 1 > n$). On a $d$-dimensional cubic lattice, the discrete edge-isoperimetric inequality bounds the number of internal edges of any $k$-vertex subset by $n \le d k - d k^{(d-1)/d}$. Substituting $w = e^{4J} - 1 < e^{4J}$ and $p = x/(1+x) < e^{-2h - 4dJ}$ yields Eq.~\eqref{eq:isoperimetric}.

For Eq.~\eqref{eq:topK_error_bound}, since $w_e \ge 0$, every omitted monomial $S$ discarded at step $t$ carries a non-negative exact contribution bounded below by $0$ (giving $\Xi_{\mathrm{kept}} \le \Xi_{\mathrm{exact}}$) and bounded above, via the FKG inequality conditioned on $s_{A_S} \equiv 1$ ($A_S = S \cap V_{\mathrm{open}}^{(t)}$), by $W(S)\,\Xi_{\mathrm{upper}}(G_{>t})$. Summing over all $S \notin \mathrm{Top}\text{-}K$ and $t = 1, \dots, |E|$ yields Eq.~\eqref{eq:topK_error_bound}.
\end{proof}

\subsection{3D Inverse Cluster Renormalization}

To reach macroscopic system sizes ($N \sim 10^7$ spins) across the wider $(J, h)$ plane within seconds, we combine the wave-front top-$K$ solver with an inverse real-space RG step mapping $b^3$ blocks ($b = 3$) onto effective superspins $(\tilde{x}, \tilde{w})$. Rather than imposing heuristic majority-rule projections, the effective couplings $(\tilde{x}, \tilde{w})$ are calibrated by matching exact transfer-matrix partition functions of linearly stacked open bars ($3\times 3\times 3$, $3\times 3\times 6$, and $3\times 3\times 9$). To extract the bulk free-energy contribution $\ln Z_{\mathrm{bulk}}(3^3)$ free of surface, edge, and corner defects on the initial RG step, we apply full 3D inclusion-exclusion,
\begin{equation}
\ln Z_{\mathrm{bulk}}(3^3) = \ln Z_{666} - 3\ln Z_{366} + 3\ln Z_{336} - \ln Z_{333},
\end{equation}
where the larger open clusters ($3\times 6\times 6$ and $6\times 6\times 6$) are evaluated via the wave-front top-$K$ solver using exact local vertex degrees $d_i \in \{3, 4, 5, 6\}$ in $x_i = \exp(-2h - 2d_i J)$ to preserve boundary $\mathbb{Z}_2$ symmetry.

\section{Numerical Benchmarks}
We validate the framework across four benchmarks executed on a single standard CPU core, comparing our analytical enclosures, contour wave-front transfer, and 3D cluster RG against exact transfer matrices, published low-temperature series \cite{Sykes1965, Guttmann1989}, and 2D Onsager results \cite{Onsager1944}.
\subsection{Two-Sided Enclosures for Free Energy and Observables in 3D}
\begin{figure*}[t]
\includegraphics[width=\textwidth]{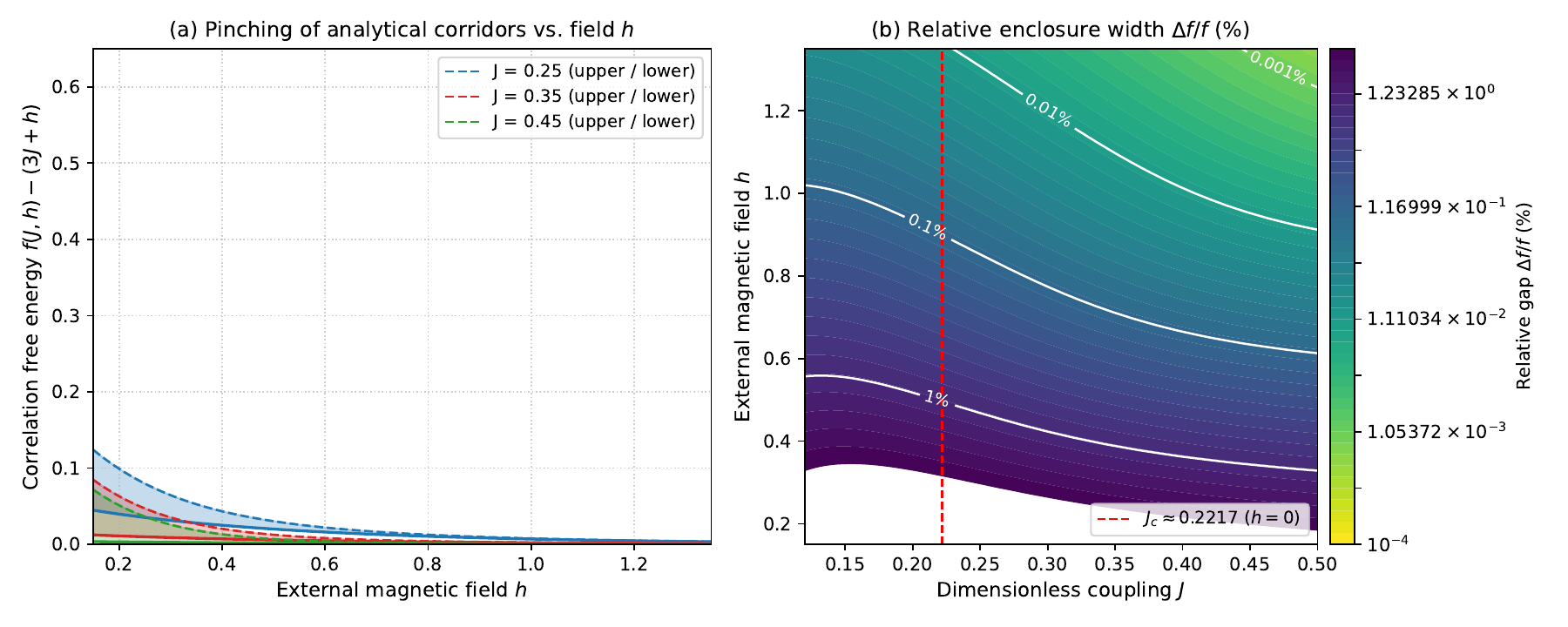}
\caption{(a) Pinching of the analytical upper bound (dashed, plaquette H\"older $r=3$) and lower bound (solid, block $2\times 2\times 2$ + FKG) for the correlation free energy $f(J, h) - (3J + h)$ as a function of external field $h$. (b) Contour map of the relative enclosure gap $\Delta f / f$ (\%) across the $(J, h)$ plane; labeled isolines mark relative accuracies of $1\%$, $0.1\%$, $0.01\%$, and $0.001\%$.}
\label{fig:3d_pinch}
\end{figure*}

Figure~\ref{fig:3d_pinch} illustrates the pinching of the analytical upper bound (plaquette H{\"o}lder, $r=3$) and lower bound (block-FKG + condensation) for the correlation free energy $f(J,h) - (3J+h)$ across the 3D $(J, h)$ plane. Table~\ref{tab:corridors_3d} lists the resulting guaranteed enclosures for $f(J, h)$, magnetization $m(J, h)$, and nearest-neighbor correlation $C_{\mathrm{nn}}(J, h)$ obtained via Corollary~3. At $(J=0.30, h=1.20)$, the free energy is bracketed to within $\pm 0.005\%$ ($2.1 \times 10^{-4}$), constraining $m$ and $C_{\mathrm{nn}}$ to within $0.005$ and $0.0085$, respectively, without any lattice summation.
\begin{table}[h]
\caption{Rigorous analytical enclosures for the 3D specific free energy $f(J, h)$, magnetization $m = \langle \sigma_i \rangle$, and nearest-neighbor pair correlation $C_{\mathrm{nn}} = \langle \sigma_i \sigma_j \rangle$.}
\label{tab:corridors_3d}
\begin{ruledtabular}
\begin{tabular}{cccc}
$(J, h)$ & $[f_{\mathrm{low}}, f_{\mathrm{high}}]$ & $[m_{\mathrm{low}}, m_{\mathrm{high}}]$ & $[C_{\mathrm{nn,low}}, C_{\mathrm{nn,high}}]$ \\
\hline
$(0.25, 0.60)$ & $[1.36613, 1.37204]$ & $[0.8667, 0.9800]$ & $[0.8580, 0.9736]$ \\
$(0.30, 0.50)$ & $[1.41076, 1.41900]$ & $[0.8304, 0.9900]$ & $[0.8750, 0.9916]$ \\
$(0.35, 0.40)$ & $[1.45716, 1.47048]$ & $[0.7338, 0.9985]$ & $[0.8793, 1.0000]$ \\
$(0.30, 1.20)$ & $[2.10252, 2.10273]$ & $[0.9912, 0.9962]$ & $[0.9847, 0.9932]$ \\
\end{tabular}
\end{ruledtabular}
\end{table}
\subsection{Cross-Verification, Large-Torus Convergence, and LTE Series}

First, on a $3 \times 3 \times 3$ periodic torus ($N=27$) at $(J=0.35, h=0.20)$, the contour top-$K$ transfer algorithm reproduces the exact $512 \times 512$ transfer-matrix value $f_{\mathrm{exact}} = 1.261130464543$ to machine precision ($|\Delta f| < 10^{-15}$) when $K$ exceeds the active front state count. Scaling to a $6 \times 6 \times 6$ periodic torus ($N = 216$ spins, $2^{216}$ states) with $K = 15\,000$ yields $f(6^3) = 1.26107670$ in $10.9\text{ s}$ on a single CPU core, matching the published two-variable Sykes--Essam--Gaunt LTE series $f_{\mathrm{LTE}}(J,h) = 3J + h + \mu u^3 + 3\mu^2 u^5 - \frac{7}{2}\mu^2 u^6 + 15\mu^3 u^7 + \dots \approx 1.261077$ \cite{Sykes1965} ($u = e^{-4J}$, $\mu = e^{-2h}$) to six significant figures. Furthermore, single-pass 2-jet propagation at $(J=0.35, h=0.20)$ reproduces the exact $3 \times 3 \times 3$ transfer-matrix magnetization $m = 0.9749697932$ to ten significant digits and simultaneously yields $f(6^3) = 1.26107670$, $m(6^3) = 0.97545054$, and magnetic susceptibility $\chi(6^3) = 0.06022765$ within $18.9\text{ s}$ ($K = 15\,000$). Because any finite external field $h > 0$ bounds the correlation length $\xi(J, h) \sim O(1)$, finite-size corrections $O(e^{-L/\xi})$ are already suppressed below $10^{-5}$ at $L = 6$.

In addition, restricting occupation counts to a single pure vacuum ($k \le N/2$) at $h = 0^+$ on the $6 \times 6 \times 6$ torus with $K = 15\,000$ accurately reproduces the zero-field spontaneous magnetization $m_0(J)$ across $J \in [0.28, 0.38]$ (Table~\ref{tab:lte_3d}), smoothly resumming the alternating-sign oscillations of truncated partial sums of the Sykes--Essam--Gaunt series $m_0(J) = 1 - 2u^3 - 12u^5 + 14u^6 - 90u^7 + 192u^8 - 792u^9 + \dots$ \cite{Sykes1965}.

\begin{table}[h]
\caption{Spontaneous magnetization $m_0(J)$ on a $6 \times 6 \times 6$ 3D torus computed via contour top-$K$ transfer ($K = 15\,000$, single pure vacuum $k \le N/2$) compared against the 7-term analytical LTE series through $O(u^9)$ \cite{Sykes1965}.}
\label{tab:lte_3d}
\begin{ruledtabular}
\begin{tabular}{ccc}
$J$ & $m_0^{\mathrm{top}\text{-}K}(6^3)$ & Analytical LTE ($O(u^9)$) \\
\hline
$0.28$ & $0.897696$ & $0.859086$ \\
$0.30$ & $0.921573$ & $0.902669$ \\
$0.32$ & $0.939980$ & $0.930974$ \\
$0.34$ & $0.954185$ & $0.950006$ \\
$0.36$ & $0.965090$ & $0.963189$ \\
$0.38$ & $0.973387$ & $0.972547$ \\
\end{tabular}
\end{ruledtabular}
\end{table}

\subsection{2D Onsager Verification and 3D Cluster Renormalization}

To verify the inverse cluster RG calibration against an exact infinite-volume analytical benchmark, we first apply a 6-step $3 \times 3 \to 1$ RG flow ($9^6 \approx 5.31 \times 10^5$ spins) with boundary subtraction ($\ln Z_{\mathrm{bulk}} = \ln Z_{6\times 6} - 2\ln Z_{3\times 6} + \ln Z_{3\times 3}$) to the 2D square lattice at $h \to 0^+$. As shown in Table~\ref{tab:rg_3d}, the method reproduces Onsager's exact free energy \cite{Onsager1944} directly at the critical coupling $J_c = \frac{1}{2}\ln(1+\sqrt{2}) \approx 0.440687$ and in the ordered phase ($J=0.55$) with relative errors of $0.93\%$ and $0.20\%$, respectively, within milliseconds.

In three dimensions, a 5-step $3^3 \to 1$ RG flow ($27^5 \approx 1.43 \times 10^7$ spins) with full 3D inclusion-exclusion boundary subtraction and exact boundary vertex degrees $d_i \in \{3,4,5,6\}$ (using $K = 15\,000$ for the open $3\times 6\times 6$ and $6\times 6\times 6$ clusters) achieves $0.004\%\text{--}0.024\%$ accuracy against the two-variable 3D LTE series at finite fields (Table~\ref{tab:rg_3d}). Here, the bulk contribution is primarily captured on the initial $3^3 \to 6^3$ subtraction step due to the short correlation length $\xi(J, h) \sim O(1)$, while subsequent iterations establish macroscopic convergence. Note that at strictly zero field ($h \to 0^+$) in 3D, open boundary vertices with reduced coordination ($d_i \in \{3,4,5\}$) facilitate finite-cluster tunneling between the two degenerate $\mathbb{Z}_2$ vacua inside the small $3\times 3\times 3$ calibration bars, introducing a systematic shift; consequently, zero-field observables in 3D are best evaluated directly via the single-vacuum ($k \le N/2$) periodic-torus solver of Table~\ref{tab:lte_3d}.

\begin{table}[h]
\caption{Verification of the inverse cluster RG flow against independent literature benchmarks: Onsager's exact 2D solution ($9^6$ spins, $h \to 0^+$) \cite{Onsager1944} and the published two-variable Sykes--Essam--Gaunt 3D LTE series through $O(u^8)$ ($27^5$ spins, $h > 0$) \cite{Sykes1965}.}
\label{tab:rg_3d}
\begin{ruledtabular}
\begin{tabular}{ccccc}
Dim. / $(J, h)$ & $f_{\mathrm{RG}}$ & Literature Ref. & Rel. Error \\
\hline
2D $(J_c, 0^+)$     & $0.9383769$ & $0.9296954$ & $0.9338\%$ \\
2D $(0.550, 0^+)$   & $1.1182351$ & $1.1159931$ & $0.2009\%$ \\
\hline
3D $(0.300, 0.25)$  & $1.1686096$ & $1.1687951$ & $0.0159\%$ \\
3D $(0.350, 0.20)$  & $1.2610116$ & $1.2611148$ & $0.0082\%$ \\
3D $(0.450, 0.15)$  & $1.5034695$ & $1.5035250$ & $0.0037\%$ \\
\end{tabular}
\end{ruledtabular}
\end{table}

\subsection{Spatially Anisotropic and Disordered 3D Ferromagnets ($8^3$ Torus)}

Finally, to demonstrate the framework in regimes lacking translational invariance or analytical series expansions, we apply the inhomogeneous formulation of Lemma~1, Theorems~1--2, and the top-$K$ contour solver to spatially anisotropic ($J_x \neq J_y \neq J_z$) and site/bond-disordered 3D ferromagnets, $J_e = \max(0.01, J_{\mathrm{axis}(e)} + \delta J_e)$ with $\delta J_e \sim \mathrm{Uniform}[-\Delta J, \Delta J]$ and random local fields $h_i \sim \mathrm{Uniform}[h_0 - \Delta h, h_0 + \Delta h]$. On a $3 \times 3 \times 3$ inhomogeneous torus with $(J_x, J_y, J_z) = (0.45, 0.30, 0.15)$, $\Delta J = 0.05$, $h_0 = 0.25$, and $\Delta h = 0.05$, the contour solver matches the exact $512 \times 512$ inhomogeneous transfer matrix ($f_{\mathrm{exact}} = 1.168713829772$) to machine precision ($|\Delta f| = 2.22 \times 10^{-16}$).

Scaling to an $8 \times 8 \times 8$ periodic torus ($N = 512$ spins, $1536$ distinct bonds) across three representative physical regimes---quasi-2D weakly coupled layers $(0.45, 0.45, 0.10)$, quasi-1D weakly coupled chains $(0.50, 0.12, 0.12)$, and strong spatial disorder $(0.35, 0.28, 0.22)$ with $\Delta J = 0.12, \Delta h = 0.10$---confirms smooth monotonic convergence with monomial budget $K \in \{2\,000, 4\,000, 10\,000\}$ strictly inside the analytical enclosures $[f_{\mathrm{ana,low}}, f_{\mathrm{ana,high}}]$ (Table~\ref{tab:aniso_3d}). Notably, even the single-site inhomogeneous FKG lower bound approximates the 512-spin free energy within $0.02\%\text{--}0.13\%$ without lattice contraction.

\begin{table*}[t]
\caption{Analytical enclosures $[f_{\mathrm{ana,low}}, f_{\mathrm{ana,high}}]$ (Theorems~1--2) and contour top-$K$ free energy convergence on an $8 \times 8 \times 8$ ($N = 512$ spins) spatially anisotropic and disordered 3D torus.}
\label{tab:aniso_3d}
\begin{ruledtabular}
\begin{tabular}{lcccccc}
Regime & $f_{\mathrm{ana,low}}$ & $f_{\mathrm{ana,high}}$ & $K=2{,}000$ & $K=4{,}000$ & $K=10{,}000$ & Time ($10\text{k}$) \\
\hline
Quasi-2D layered & $1.26316$ & $1.91423$ & $1.2633572$ & $1.2633868$ & $1.2634201$ & $56.2\text{ s}$ \\
Quasi-1D chain   & $1.07486$ & $1.87954$ & $1.0759486$ & $1.0760858$ & $1.0763300$ & $55.7\text{ s}$ \\
Strong disorder  & $1.22064$ & $1.46898$ & $1.2208365$ & $1.2208774$ & $1.2209322$ & $55.5\text{ s}$ \\
\end{tabular}
\end{ruledtabular}
\end{table*}

\section{Discussion and Conclusion}

We have presented a unified idempotent lattice-gas framework that bridges rigorous statistical-mechanical inequalities with practical single-core algorithms for Ising models in external fields and general weighted graphs. By isolating the magnetic field within a one-dimensional Bernoulli filter, the approach avoids the sign and symmetry obstructions that hinder Pfaffian and cluster Monte Carlo methods at $h \neq 0$, enables single-pass 2-jet automatic differentiation for magnetization and susceptibility, and naturally generalizes to spatially anisotropic couplings via majorization.

For spatially inhomogeneous and frustrated systems---such as Edwards--Anderson spin glasses where couplings $J_{ij}$ take both signs ($w_{ij} = e^{4J_{ij}} - 1 \in (-1, \infty)$)---the algebraic factorization of Lemma~1 and the contour integral representation in Eq.~\eqref{eq:contour_integral} remain exact without modification, since $1 + w_{ij} = e^{4J_{ij}} > 0$ holds universally. In the wave-front top-$K$ solver, signed weights are accommodated simply by ranking monomials according to their absolute physical weight $|W(S)| = |c_S| \prod_{i \in S} p_i$, optionally preceded by a local gauge transformation ($\sigma_i \to -\sigma_i$ on selected sublattices) to minimize the number of negative bonds. On the analytical side, while the FKG lower bound of Theorem~2 relies on ferromagnetic monotonicity ($w_{ij} \ge 0$) and must be replaced by a variational Gibbs--Bogoliubov block bound in the presence of frustration, the fractional cluster H\"older upper bound of Theorem~1 remains valid upon bounding each signed edge factor by $\max(1, 1 + w_{ij} s_i s_j)$.

Beyond deterministic wave-front contractions, expressing $\Xi_G(\mathbf{p}, \mathbf{w})$ as an expectation over an independent Bernoulli product measure also suggests a direct stochastic estimator. Unlike conventional Markov Chain Monte Carlo (MCMC) methods---which suffer from autocorrelation times and require thermodynamic integration over parameter grids to reconstruct $\ln Z$---independent Bernoulli sampling yields an unbiased, autocorrelation-free estimator of the partition function directly in high-field or high-temperature regimes. While naive Bernoulli sampling encounters rare-event variance blow-up at low temperatures ($w \gg 1, p \ll 1$), tilting the sampling distribution toward the variational block or mean-field occupation $p_0^*$ derived from our lower-bound optimization provides a natural importance-sampling proposal that suppresses variance without Markov chain burn-in.

Finally, it is important to note the clear regime boundary of the deterministic top-$K$ truncation step: in a narrow neighborhood of the zero-field critical point $(J_c, h = 0)$, diverging correlation lengths generate an entropic proliferation of intermediate-size clusters ($k \sim N/2$) that overwhelms individual monomial suppression, requiring singular-value tensor compression (such as HOTRG) or finite-size Binder analysis on small tori. Across the remainder of the $(J, h)$ phase diagram---including moderate-to-strong external fields, low-temperature ordered phases, anisotropic lattices, and higher dimensions ($d \ge 3$)---the combination of plaquette H\"older upper bounds, block-FKG lower bounds, inverse cluster RG, and contour top-$K$ wave-front transfer provides rapid, mathematically guaranteed evaluations on standard desktop hardware.

Future extensions of the cluster renormalization scheme include incorporating self-consistent mean-field boundary conditions $h_{\mathrm{eff}}(i) = (2d - d_i)J m_{\mathrm{blk}}$ to suppress finite-block vacuum tunneling at $h \to 0^+$, as well as retaining next-nearest-neighbor diagonal superspin couplings $\tilde{w}_{\mathrm{diag}}$ to achieve five-digit accuracy across critical regimes.

\section*{Data Availability and AI Disclosure}
The Python code and Jupyter notebooks reproducing all numerical benchmarks, tables, and figures in this study are openly available at \url{https://github.com/veyvlet/idempotent-ising/tree/main/paper1}.

During the preparation of this work, the author used large language models as an auxiliary tool to assist with verifying mathematical derivations, structuring benchmark scripts, and refining the English prose. All physical concepts, theoretical formulations, and algorithmic designs are the original work of the author, who has independently verified all proofs and numerical results and takes full responsibility for the content of the publication.

\end{document}